\documentclass[11pt,letterpaper]{article}
\usepackage[margin=1in]{geometry}
\usepackage[T1]{fontenc}
\usepackage{lmodern,amsmath,amssymb,amsthm,microtype,xcolor}
\definecolor{navy}{rgb}{0,0,.45}
\usepackage[colorlinks,allcolors=navy]{hyperref}
\hypersetup{pdftitle={Refuting the Noisy k-LIN Conjecture},
  pdfauthor={Zihan Zhang and Jiaqing Zhu}}
\newtheorem{theorem}{Theorem}[section]
\newtheorem{conjecture}[theorem]{Conjecture}
\newtheorem{lemma}[theorem]{Lemma}
\newtheorem{proposition}[theorem]{Proposition}
\newcommand{\F}{\mathbb{F}}
\newcommand{\Poly}{\mathcal{P}}
\newcommand{\eps}{\varepsilon}
\DeclareMathOperator{\Unif}{Unif}
\DeclareMathOperator{\wt}{wt}
\DeclareMathOperator{\supp}{supp}
\DeclareMathOperator{\diag}{diag}
\DeclareMathOperator{\im}{im}
\newcommand{\dmin}{d_{\min}}
\newcommand{\arxiv}[1]{\href{https://arxiv.org/abs/#1}{arXiv:#1}}
\newcommand{\thmref}[2]{\hyperref[#2]{#1~\ref*{#2}}}
\DeclareMathOperator{\negl}{negl}

\title{Refuting the Noisy $k$-LIN Conjecture}

\author{Zihan Zhang\thanks{School of Computing and Data Science, The University of Hong Kong.
  \href{mailto:zihanz@hku.hk}{\texttt{zihanz@hku.hk}}}
  \and Jiaqing Zhu\thanks{School of Electronics Engineering and Computer Science, Peking University.
  \href{mailto:zhujiaqing@stu.pku.edu.cn}{\texttt{zhujiaqing@stu.pku.edu.cn}}}}
\date{}

\begin{document}
\makeatletter
\renewcommand{\@maketitle}{%
  \newpage
  \null
  \begingroup
    \centering
    {\LARGE\@title\par}%
    \vskip 1.5em%
    {\large
      \lineskip .5em%
      \begin{tabular}[t]{c}\@author\end{tabular}\par}%
  \endgroup
  \vskip .5em
}
\makeatother
\maketitle
\begin{abstract}
We refute both the decisional and search noisy $k$-LIN
conjectures of Ghosal, Hair, Jain, and Sahai (STOC 2025)
over large prime fields.
For any fixed $\eps,\delta>0$ and infinitely many $n$,
we construct supports with $n$ variables and
$n<m=O(n^{1+\delta})$ equations, each involving
exactly $k=\Theta(\log n)$ variables.  
Every set of $t\le n^{\Omega(1)}$ equations involves
at least $(1-o(1))kt$ distinct variables.
At noise rate $(\log n)^{-1-\eps}$, a deterministic
polynomial-time algorithm distinguishes noisy answers
from uniform with negligible error for every assignment
of nonzero coefficients over $\F_p$, where $p=n^{\Omega(1)}$.
Moreover, under independent uniform nonzero coefficients,
we recover the entire secret in deterministic polynomial
time with high probability.
 
\end{abstract}

\section{Introduction} 
Given a public matrix $A$, can we distinguish noisy
linear measurements $A\mathbf s+\mathbf e$ of a uniformly
random secret $\mathbf s$ from uniformly random answers?
In Learning Parity with Noise (LPN)~\cite{BFKL94},
$A$ is uniform over $\F_2^{m\times n}$, where $\F_2$
is the binary field, and each answer is independently
flipped with probability $\eta<1/2$.
Learning with Errors (LWE)~\cite{Reg05} uses a uniformly
random matrix over $\mathbb Z_q$, the ring of integers
modulo $q$, typically with $q=\operatorname{poly}(n)$, and small
additive errors modulo $q$.

In both settings, computing a single answer typically
requires reading $\Theta(n)$ coordinates of the secret.
A natural way to reduce this cost is to restrict
each equation to $k\ll n$ variables.
In \emph{noisy $k$-}LIN over the prime field $\F_p$
of $p$ elements, each answer takes the form
\[
 y_i=\sum_{j\in S_i}A_{i,j}s_j+e_i,
 \qquad |S_i|=k,\quad A_{i,j}\in\F_p^{*},
\]
where each error is independently zero with probability
$1-\eta$ and otherwise uniform over
$\F_p^{*}=\F_p\setminus\{0\}$.
When $p=2$, every nonzero coefficient equals one,
so each answer is the XOR of $k$ secret bits,
independently flipped with probability $\eta$.
This special case is known as \emph{noisy $k$-}XOR.
In this work, we focus on the large-field regime
$p=n^{\Omega(1)}$ and the question below.
\[\textit{How does the \emph{support} of $A$, specified by
the sets $S_1,\ldots,S_m$, affect computational
hardness?}\]

A natural requirement is that every small set of rows be linearly
independent. Indeed, a linear dependence among $r$ rows yields a
consistency check that survives whenever all $r$ rows are uncorrupted,
an event of probability $(1-\eta)^r$.
In particular, if $r=o(1/\eta)$, the check succeeds with probability
$1-o(1)$ on noisy instances, but with probability only $1/p$ on
uniform instances.
A simple combinatorial condition guaranteeing such independence
is \emph{expansion}.
Suppose that, for some parameter $\gamma$, every set
of $t$ equations, $1\le t\le T$, involves more than
$\gamma kt$ distinct variables.
When $\gamma=1/2$, some variable must appear exactly
once among the $kt$ occurrences, ruling out any linear
dependence involving all $t$ rows.
Thus any $T$ answers are jointly uniform given $A$.

Does this local uniformity imply computational hardness
when all $m$ answers are available?
The conjectured hardness of noisy linear equations
over expanders dates back to Alekhnovich~\cite{Ale03}
and was later revisited by Barak~\cite{Bar14}.
This conjecture is supported by a long line of
Sum-of-Squares lower bounds for refuting XOR instances
and more general constraint satisfaction
problems~\cite{Gri01,Sch08,KMOW17}, in which expansion
plays a central role.
Applebaum, Barak, and Wigderson~\cite{ABW10} showed that,
under suitable parameters, noisy parity over expanding
matrices fools local tests, linear tests, and low-degree
polynomials.
Further evidence comes from statistical-query lower
bounds for related planted constraint satisfaction
problems~\cite{FPV15}.
We refer to~\cite{App16} for a broader survey of the
cryptographic hardness of local functions, and
to~\cite{KM25} for recent results on refuting
$k$-LIN over larger fields.

The cryptographic appeal of noisy linear equations
lies in the possibility of using a hidden short
linear dependence as a trapdoor.
This idea underlies the encryption schemes of
Alekhnovich~\cite{Ale03} and Applebaum, Barak,
and Wigderson~\cite{ABW10}.
In particular, the latter use a secret set of rows
of a sparse binary matrix whose sum is zero.
Bogdanov, Kothari, and Rosen~\cite{BKR23} later
exploited a similar cancellation through planted
hyperloops in local pseudorandom generators.

Applebaum, Barak, and Wigderson~\cite{ABW10}
also asked whether the standard planted clique
conjecture could be used to construct public-key
encryption.
Ghosal, Hair, Jain, and Sahai~\cite{GHJS25}
addressed this question by combining the planted
clique conjecture with the hardness of noisy
$k$-LIN over expanders.
In their decision-based construction, the support
of $A$ is derived from a graph with a planted clique,
and the sender encodes a bit by choosing between
noisy and uniform answers.
Knowledge of the clique reveals a small subsystem
with more equations than variables that is unlikely
to contain any errors.
This allows the recipient to distinguish the two
cases by Gaussian elimination.

For a constant $0<\rho<1/2$, the standard planted
clique conjecture asserts that no polynomial-time
test can distinguish, with constant advantage,
$G(N,1/2)$ from the same model with a clique planted
on $N^{1/2-\rho}$ uniformly chosen vertices.
Assuming hardness against tests of size
$N^{(\log N)^{\Omega(1)}}$, the security proof
of~\cite{GHJS25} replaces the planted graph with
an ordinary random graph.
The resulting matrix has strong expansion with
high probability, but retains structure inherited
from the graph.
Hardness for uniformly random supports therefore
need not apply.
This motivates the decision and search conjectures
of~\cite{GHJS25} for \emph{every} sufficiently
expanding matrix with independent, uniformly random
nonzero coefficients over a large prime field.

The search version of noisy $k$-LIN is also of
independent interest in cryptography.
Search-to-decision reductions are known for noisy
$k$-XOR over randomly sampled matrices~\cite{App16,BSV19},
but they require additional equations, and it is
unclear whether they extend to arbitrary expanding
matrices.
Ghosal, Hair, Jain, and Sahai~\cite{GHJS25} therefore
formulated a separate search conjecture and used it
as the basis for another public-key encryption scheme.

Despite the evidence for hardness, the possibility
that the choice of expander matters for cryptographic
security was already raised by Oliveira, Santhanam,
and Tell~\cite{OST19}.
They exploited the low circuit complexity of the
neighbor function to obtain unconditional attacks
on Goldreich's pseudorandom generator at
quasipolynomial stretch, as well as conditional
results at polynomial stretch.
Ghosal, Hair, Jain, and Sahai~\cite[Remark~1.5]{GHJS25}
discussed these attacks in the context of their
noisy $k$-LIN conjecture.

More recently, two works showed that expansion alone
cannot guarantee hardness over $\F_2$.
B\l asiok, Lou, Rosen, and Sudan~\cite{BLRS26}
constructed explicit expanders on which noisy
$k$-XOR can be distinguished from uniform at a
constant noise rate, with quasipolynomially many
equations.
Hair and Sahai~\cite{HS26} subsequently obtained
a construction with polynomially many equations
and constant arity, tolerating arbitrary errors
of any fixed relative weight below $1/2$.
Both results exploit algebraic structure that can
disappear when the nonzero coefficients are chosen
independently at random.
This leaves open the central question for noisy
$k$-LIN over large prime fields.
\begin{center}
\emph{Do random coefficients restore hardness on
every sufficiently expanding matrix?}
\end{center}

We answer this question negatively for both decision
and search.
We construct nearly lossless expanders on which
distinguishing is easy for \emph{every} nonzero
weighting.
Moreover, under random weights, we can recover
the entire secret with high probability.

\subsection{The conjectures and our results}

Let $I\in\{0,1\}^{m\times n}$ have exactly $k$ ones in each row.
For $S\subseteq[m]$, write
\[
 \Gamma_I(S)=\{j\in[n]:I_{ij}=1\text{ for some }i\in S\}
\]
for the variables appearing in the equations indexed by $S$.
Following~\cite[Definition~3.2]{GHJS25}, we call $I$ \emph{$(\gamma,k,T)$-expanding} if
\[
 |\Gamma_I(S)|\ge\gamma k|S|
 \qquad\text{for every }S\subseteq[m]\text{ with }|S|\le T.
\]

A \emph{weighting} of $I$ over $\F_p$ replaces each
one by a nonzero field element.
In a \emph{random weighting}, these elements are
independent and uniform over $\F_p^{*}$.
Given a support $I$ and a noise rate $\eta$, let
$A$ be a random weighting of $I$,
$\mathbf s\sim\Unif(\F_p^n)$, and
$\mathbf U\sim\Unif(\F_p^m)$.
Each $e_i$ is zero with probability $1-\eta$
and otherwise uniform over $\F_p^{*}$.
The random variables $A,\mathbf s,\mathbf U,e_1,\ldots,e_m$
are mutually independent.
Write $\mathbf y=A\mathbf s+\mathbf e$.
All logarithms are base two. 
We write $\negl(n)$ for a nonnegative function that is smaller
than $n^{-c}$ for every constant $c>0$ and all sufficiently large $n$.

\begin{conjecture}[Noisy $k$-LIN, {\cite[Conjecture~4.3]{GHJS25}}]
\label{conj:decision}
There exists a constant $\gamma\in(1/2,1)$ such that
the following holds for all constants $\alpha\in(0,1)$
and $\varsigma>0$.
Let $p=n^{\Omega(1)}$ be prime, $k=\Omega(\log n)$,
and $\eta=(\log n)^{-\varsigma}$.
For all sufficiently large $n$, every
$(\gamma,k,2^{(\log n)^\alpha})$-expanding matrix $I$
and every polynomial-size adversary $D$ satisfy
\[
 \left|
 \Pr_{A,\mathbf s,\mathbf e}[D(A,\mathbf y)=1]
 -
 \Pr_{A,\mathbf U}[D(A,\mathbf U)=1]
 \right|\le\frac14.
\]
\end{conjecture}

\begin{conjecture}[Search Noisy $k$-LIN, {\cite[Conjecture~4.4]{GHJS25}}]
\label{conj:search}
There exists a constant $\gamma\in(1/2,1)$ such that
the following holds for all constants $\alpha\in(0,1)$
and $\varsigma>0$.
Let $p=n^{\Omega(1)}$ be prime, $k=\Omega(\log n)$,
and $\eta=(\log n)^{-\varsigma}$.
For all sufficiently large $n$, every
$(\gamma,k,2^{(\log n)^\alpha})$-expanding matrix $I$
and every polynomial-size adversary $\mathcal A$ satisfy
\[
 \Pr_{A,\mathbf s,\mathbf e}
 [\mathcal A(A,\mathbf y)=\mathbf s]\le\frac14.
\]
\end{conjecture}

\begin{theorem}[Decision]\label{thm:main}
Fix constants $\eps,\delta>0$ and set
$\eta=(\log n)^{-1-\eps}$.
There exist a constant $a>0$ and a deterministic
polynomial-time distinguisher $D$ such that,
for infinitely many $n$, there exist a prime
$p=n^{\Omega(1)}$ and a support
$I\in\{0,1\}^{m\times n}$ with
$n<m=O(n^{1+\delta})$ and $k=\Theta(\log n)$
satisfying
\[
 |\Gamma_I(S)|\ge\bigl(1-O(1/\log n)\bigr)k|S|
 \qquad\text{for all }S\subseteq[m]
 \text{ with }|S|\le n^a.
\]
For every weighting $A$ of $I$ over $\F_p$,
\[
 \Pr[D(A,\mathbf y)=1]\ge1-\negl(n),
 \qquad
 \Pr[D(A,\mathbf U)=1]\le\negl(n).
\]
\end{theorem}

\begin{theorem}[Search]\label{thm:search}
For the same parameters and supports as in
\thmref{Theorem}{thm:main}, there exists a
deterministic polynomial-time algorithm $\mathcal A$
such that, under random weights,
\[
 \Pr[\mathcal A(A,\mathbf y)=\mathbf s]
 \ge 1-\negl(n).
\]
\end{theorem}

For any fixed $\gamma<1$ and $\alpha\in(0,1)$, the expansion ratio eventually exceeds $\gamma$ and $2^{(\log n)^\alpha}\le n^a$.
Taking $\varsigma=1+\eps$ and averaging over $A$ gives a gap of $1-\negl(n)$, contradicting \thmref{Conjecture}{conj:decision} and \thmref{Conjecture}{conj:search}. Moreover, for every fixed $\beta\in(0,1)$, the supports in both
theorems can be chosen to satisfy the \emph{non-compression}
condition of~\cite[Definition~4.5]{GHJS25}, namely,
\[
 |\Gamma_I(S)|\ge |S|^\beta
 \qquad\text{for every }S\subseteq[m].
\]
This follows from \thmref{Lemma}{lem:global} by additionally
requiring that $1-1/d\ge\beta$ when choosing the constant
dimension $d$.

\paragraph{Concurrent related work.}
While preparing this manuscript for public release, we learned of a related
note by Claude,
\href{https://github.com/anthropics/crypto-notes/tree/main/notes/000032-pke-from-linearly-many-equations}
{\emph{Encryption from Linearly Many Noisy Three-Term Equations}}
(Note 000032, 2026).
Section 5 of the note develops a polynomial-multiplier test over binary
extension fields. Section 6 suggests a possible counterexample to the
decisional conjecture over large prime fields at noise rates
$O((\log n)^{-2})$, but gives no proof.

In this paper, we refute both the decisional and search conjectures
at noise rate $(\log n)^{-1-\eps}$ for every fixed $\eps>0$,
with nearly lossless expansion and a near-linear number of equations.
Both of our main results and their proofs were obtained before the
release of Claude's note.

\subsection{Technical overview}

The constructions of~\cite{BLRS26,HS26} rely on the fact
that over $\F_2$, each column of $A$ is determined by its
support. By carefully choosing the supports, they ensure
that the noiseless answers $A\mathbf s$, 
can be represented by low-degree polynomials.
This enables efficient distinguishing via Reed--Muller
decoding~\cite{BLRS26} or simple linear-algebraic
tests~\cite{HS26}.

Over a large prime field, random weights can destroy this
low-degree structure even when the supports retain the
same geometry. We overcome this barrier for decision
by exploiting the geometry of the supports rather than
the algebraic structure of the weights. 

\paragraph{Decision part.}
Rather than seeking a low-degree polynomial representation
of the noiseless answers $A\mathbf s$, we use low-degree
polynomials to eliminate the errors directly.
Our starting point is the classical error-location
method~\cite{WB86,Pel92,DK94}.
Index the $m=p^d$ equations by $\F_p^d$, let $L_R$
be the evaluation code of degree-at-most-$R$ polynomials,
where $R<p$, and let $C=\operatorname{im}(A)$.
Write $C\star L_R$ for the span of their coordinatewise
products. If there are fewer than
$D_R=\dim L_R=\binom{R+d}{d}$ errors, there exists a
nonzero locator $\ell\in L_R$ satisfying
\[
 \ell\star e=0
 \quad\Longrightarrow\quad
 y\star\ell\in C\star L_R.
\]
This suggests testing for the existence of such a nonzero
$\ell$. By Schwartz--Zippel and a union bound, a uniform
input passes the test with probability at most
$p^{D_R+\dim(C\star L_R)-(1-R/p)m}$.
We thus need a large locator space $L_R$ but a small
product space $C\star L_R$.

Writing $A_j$ for the $j$th column of $A$, the immediate
bound $\dim(C\star L_R)\le \sum_{j=1}^n\dim(A_j\star L_R)\le nD_R$ is far too large,
because we need $D_R>\eta m$ to locate errors.
Thus, we need to reduce the contribution of each column without
shrinking the locator space itself.

The key observation is that $A_j\star\ell$ depends only
on the restriction of $\ell$ to the support of $A_j$.
This motivates choosing column supports to be
low-dimensional affine subspaces.
Indeed, restricting a degree-$R$ polynomial to a
$b_j$-dimensional affine subspace $F_j$ reduces the
number of variables from $d$ to $b_j$ without increasing
its degree. If $F_j$ is the support of $A_j$, then
\[
 \dim(A_j\star L_R)
 \le \dim(L_R|_{F_j})
 =\binom{R+b_j}{b_j},
 \qquad
 \dim(C\star L_R)\le\sum_j\binom{R+b_j}{b_j}=:B_R.
\]
Crucially, this dimension reduction is independent of
the weights. Affine supports allow us to retain
a large global locator space while keeping the total
dimension of its local restrictions small.

To implement the distinguisher, fix affine coordinates
$\phi_{F_j}:\F_p^{b_j}\to F_j$ and write
$t_j=\phi_{F_j}^{-1}$.
Represent the locator by a polynomial $P$, and replace
$s_j(P\circ\phi_{F_j})$ by an independent local
polynomial $H_j$ of degree at most $R$. This gives
the linear system
\begin{equation}\label{eq:test}
 y_{\mathbf z}P(\mathbf z)
 =
 \sum_{j:\mathbf z\in F_j}
 A_{\mathbf z,j}H_j(t_j(\mathbf z)).
\end{equation}
We can test for a solution with $P\ne0$ by Gaussian
elimination. Our layered support construction achieves
the desired expansion while ensuring
$\eta m=o(D_R)$, $R=o(p)$, $D_R=o(m)$,
and $B_R\le m/16$.

\paragraph{Search part.}
The linear system in~\eqref{eq:test} discards the
identities $H_j=s_j(P\circ\phi_{F_j})$.
If these identities hold, then any point
$\mathbf z\in F_j$ with $P(\mathbf z)\ne0$ reveals
$s_j=H_j(t_j(\mathbf z))/P(\mathbf z)$.
Recovery thus faces two obstacles: 
Since the linearization treats the $H_j$ as independent
polynomials, a solution need not satisfy
$H_j=s_j(P\circ\phi_{F_j})$.
Even if these identities hold, we still cannot recover
$s_j$ when $P$ vanishes everywhere on $F_j$.

Random weights overcome the first obstacle.
For any solution, let $G_j=H_j-s_j(P\circ\phi_{F_j})$.
Then on every uncorrupted row indexed by $\mathbf z$, we have
\[
 \sum_{j:\mathbf z\in F_j}
 A_{\mathbf z,j}G_j(t_j(\mathbf z))=0.
\] 
The key observation is that each nonzero $G_j$ has
low degree and is therefore nonzero on most of its
support. Let $J=\{j:G_j\ne0\}$ and let $T$ be the set of error-free rows 
on which at least one local polynomial has a nonzero evaluation, i.e.
\[
 T=\{\mathbf z\notin E:
       G_j(t_j(\mathbf z))\ne0
       \text{ for some }j\in J
       \text{ with }\mathbf z\in F_j\},
\]
where $E$ is the set of error positions.
Although the supports may overlap, the layered structure
allows us to control their overlap through a weighted
counting argument. In particular,
$|T|\ge 8q$ for $q=\sum_{j\in J}q_j$,
where $q_j$ is the number of coefficients of the
nonzero polynomial $G_j$.
Each row in $T$ gives a random equation that holds
with probability at most $1/(p-1)$.
Since different rows have independent weights,
the probability that a fixed collection of polynomials
satisfies all these equations is at most $(p-1)^{-|T|}$.
Taking a union bound over the $p^q$ possible choices
for fixed $J$ and all possible $J$ rules out all nonzero
solutions with overwhelming probability. 

To overcome the second obstacle, we recover every variable
$s_j$ for which some solution has a locator $P$ that is
nonzero somewhere on $F_j$. We subtract the contributions
of the recovered variables and repeat.
Let $U$ be the union of the supports of all unrecovered
variables at the beginning of a round, and let $U'$
be the corresponding union after the round. 
Every polynomial vanishing on the current error set
$E\cap U$ must also vanish on $U'$; otherwise, another
variable could be recovered.
The key observation is that every translation of $D_R$
independent evaluation points remains independent.
By averaging over translations, some translation
contains at least $D_R|U'|/m$ points in $U'$.
Thus vanishing on $U'$ imposes at least $D_R|U'|/m$
independent constraints, whereas vanishing on $E\cap U$
imposes at most $|E\cap U|$ constraints. Consequently,
\[
 \frac{D_R}{m}|U'|\le |E\cap U|\le 2\eta|U|.
\]
Since $\eta m=o(D_R)$, we have $|U'|\le |U|/2$.
Thus $O(\log m)$ rounds suffice to recover the entire secret.

\section{Preliminaries}\label{sec:prelim}

We use boldface for vectors and ordinary type for scalars, so the $i$th coordinate of $\mathbf v$ is $v_i$.
Write $[r]=\{1,\ldots,r\}$ and $\F_p^{*}=\F_p\setminus\{0\}$ for a prime $p$.
All vector spaces, dimensions, and ranks are over $\F_p$.
The constants implicit in $O_d(\cdot)$ and $\Theta_d(\cdot)$ may depend on the fixed ambient dimension $d$.

\paragraph{Codes and coordinatewise products.}
For $\mathbf v\in\F_p^m$, let $\supp(\mathbf v)=\{i:v_i\ne0\}$ and $\wt(\mathbf v)=|\supp(\mathbf v)|$.
A linear code is a subspace $C\subseteq\F_p^m$.
For a nonzero code, its minimum distance is $\dmin(C)=\min_{\mathbf 0\ne\mathbf c\in C}\wt(\mathbf c)$.
The code generated by matrix $A\in \F_p^{m\times n}$ is defined as $\im(A)=\{A\mathbf s:\mathbf s\in\F_p^n\}$.
For vectors $\mathbf u,\mathbf v$ and codes $C,L$ of length $m$, define
\[
 (\mathbf u\star\mathbf v)_i=u_iv_i,\qquad
 C\star L=\operatorname{span}\{\mathbf c\star\boldsymbol\ell:\mathbf c\in C,\ \boldsymbol\ell\in L\}.
\]
In particular, $\boldsymbol\ell\star\mathbf e=\mathbf 0$ exactly when $\boldsymbol\ell$ vanishes on $\supp(\mathbf e)$.

\paragraph{Reed--Muller codes.}
Let $\Poly_b(R)$ be the space of polynomials in $b$ variables of total degree at most $R$.
Write $M_b(R)=\binom{R+b}{b}$ for its dimension.
We order the points of $\F_p^b$ lexicographically using the representatives $0,\ldots,p-1$.
For $0\le R<p$, the Reed--Muller code of order $R$ is
\[
 L_{b,R}=\{(P(\mathbf z))_{\mathbf z\in\F_p^b}:P\in\Poly_b(R)\}.
\]
A nonzero polynomial of total degree at most $R$ has at most $Rp^{b-1}$ zeros~\cite{Sch80,Zip79}.
Thus evaluation is injective and
\[
 \dim L_{b,R}=M_b(R),\qquad \dmin(L_{b,R})\ge(1-R/p)p^b.
\]
When the ambient dimension \(b\) is clear from context, we abbreviate \(L_{b,R}\) as \(L_R\).

\paragraph{Affine subspaces.}
Let $W\subseteq\F_p^d$ be a $b$-dimensional linear subspace.
Adding a fixed vector $\mathbf z_0$ to each point of $W$ gives the \emph{translate}
\[
 \mathbf z_0+W=\{\mathbf z_0+\mathbf w:\mathbf w\in W\}.
\]
Such a set is a $b$-dimensional affine subspace, or \emph{$b$-flat}.
A $1$-flat is a line and a $(d-1)$-flat is a hyperplane.
The translates of a fixed $W$ are its cosets.
Two cosets $\mathbf z+W$ and $\mathbf z'+W$ coincide if $\mathbf z-\mathbf z'\in W$ and are disjoint otherwise.
Each contains $p^b$ points, so the distinct cosets partition $\F_p^d$ into $p^{d-b}$ flats.

\paragraph{The Loomis--Whitney inequality.}
For each $j\in[d]$, let
$\pi_j:\F_p^d\to\F_p^{d-1}$ denote the projection
that deletes the $j$th coordinate.
The finite Loomis--Whitney inequality~\cite{LW49}
states that every $S\subseteq\F_p^d$ satisfies
\begin{equation}\label{eq:LW}
 |S|^{d-1}\le\prod_{j=1}^d|\pi_j(S)|.
\end{equation} 

\section{Constructing expanding matrices}\label{sec:expand}

We index the rows of $I$ by the points of $\F_p^d$ in lexicographic order.
We construct $I$ so that every row has exactly $k$ nonzero
entries, every column is supported on an affine flat, and
every sufficiently small set of rows has nearly $k$ times
as many neighbors.
\subsection{The construction of expanding matrix}\label{sec:layers}

For each $i\in[k]$, let $\mathcal F_i$ be a
partition of $\F_p^d$ into affine flats.
That is, $\mathcal F_i$ is a collection of pairwise
disjoint affine flats whose union is $\F_p^d$,
\[
 \F_p^d=\bigsqcup_{F\in\mathcal F_i}F.
\]
For each flat $F\in\mathcal F_i$, we introduce
a column indexed by $(i,F)$ whose entries are
given by
\[
 I_{\mathbf z,(i,F)}=
 \begin{cases}
  1 & \text{if } \mathbf z\in F,\\
  0 & \text{otherwise}.
 \end{cases}
\]
Following~\cite[Section~3.1]{HS26}, we call the
block of columns arising from the partition
$\mathcal F_i$ the $i$th \emph{layer}.
Since $\mathcal F_i$ is a partition, every point
$\mathbf z\in\F_p^d$ belongs to a unique flat
$F_i(\mathbf z)\in\mathcal F_i$.
Thus every row has weight exactly $k$.
 
\paragraph{Choosing the partitions.}
We adapt the affine partitions of~\cite[Section~3.1]{HS26}.
Choose distinct $a_1,\ldots,a_K\in\F_p$ and define
\[
 \lambda_i(\mathbf z)=\sum_{j=1}^d a_i^{j-1}z_j,\qquad i\in[K].
\]
In layer $i$, first partition the points according to the value of $\lambda_i$.
Independently for each $(i,c)\in[K]\times\F_p$, choose a uniform $h$-dimensional subspace $W_{i,c}$ of $\ker\lambda_i$.
Partition the hyperplane $\lambda_i(\mathbf z)=c$ into the distinct cosets of $W_{i,c}$ that it contains.
Equivalently,
\[
 \mathcal F_i=\{\mathbf z+W_{i,\lambda_i(\mathbf z)}:\mathbf z\in\F_p^d\}.
\]
Two distinct points $\mathbf z,\mathbf z'$ \emph{collide} in layer $i$ if they share a column.
This happens precisely when
\[
 \lambda_i(\mathbf z)=\lambda_i(\mathbf z')=c
 \quad\text{and}\quad \mathbf z-\mathbf z'\in W_{i,c}.
\]

\subsection{Expansion analysis}\label{sec:small}

\begin{lemma}[{Small-set expansion, adapted from~\cite[Lemma~3.2]{HS26}}]
\label{lem:expansion}
Fix an integer $d\ge5$. In the construction above, set
$h=d-3$ and $K=\lceil\log p\rceil$, and let
$T=\lfloor p^{1/(4d)}\rfloor$.
With probability $1-o(1)$ as $p\to\infty$, every
$S\subseteq\F_p^d$ with $|S|\le T$ satisfies
\[
 |\Gamma_I(S)|\ge(K-d+1)|S|.
\]
\end{lemma}
\begin{proof}
Suppose $S$ is a smallest counterexample.
If a point of $S$ collides with other points in at most $d-1$ layers, it has at least $K-d+1$ neighbors unique to it in $S$.
Removing it would leave a smaller counterexample.
Thus every point of $S$ participates in collisions in at least $d$ layers.

\paragraph{Counting collisions.}
Collisions within a hyperplane depend on the same random subspace and can be highly correlated.
We therefore select just one collision from each hyperplane in which a collision occurs.
Call $\lambda_i(\mathbf z)=c$ \emph{active} if two distinct points of $S$ on this hyperplane collide in layer $i$.
The number $a$ of active hyperplanes satisfies $1\le a\le K|S|/2\le KT/2$, since each accounts for at least two of the $K|S|$ incidences between points and hyperplanes.

\paragraph{Locating the points.}
For each point of $S$, choose $d$ active hyperplanes through it from distinct layers $i_1,\ldots,i_d$.
The coefficient matrix of the defining equations has Vandermonde determinant
\[
 \det\bigl(a_{i_r}^{\,j-1}\bigr)_{r,j=1}^d
 =\prod_{1\le r<s\le d}(a_{i_s}-a_{i_r})\ne0.
\]
Thus each such choice of $d$ hyperplanes determines a unique point.
Therefore knowing the $a$ active hyperplanes restricts $S$ to at most $\binom{a}{d}\le a^d$ candidate points.

\paragraph{Bounding the probability.}
Fix any $a$ of the $Kp$ hyperplanes as a possible active set.
We can list the candidate points before sampling the subspaces $W_{i,c}$.
To witness a collision on each chosen hyperplane, select two distinct candidate points lying on it.
Each point has at most $a^d$ possible locations, so each pair has at most $a^{2d}$ choices. Over all $a$ hyperplanes this gives at most $(a^{2d})^a=a^{2da}$ choices.

For a fixed pair $\mathbf z,\mathbf z'$ on $\lambda_i(\mathbf z)=c$, the difference $\mathbf z-\mathbf z'$ is a nonzero vector in $\ker\lambda_i$.
Since $W_{i,c}$ is a uniform $(d-3)$-dimensional subspace of this $(d-1)$-dimensional space,
\[
 \Pr[\mathbf z-\mathbf z'\in W_{i,c}]
 =\frac{p^{d-3}-1}{p^{d-1}-1}<p^{-2}.
\]
The chosen pairs involve independent subspaces, so all $a$ collisions occur with probability at most $p^{-2a}$.
A union bound over hyperplanes and pairs bounds the failure probability by
\[
\begin{aligned}
 \sum_{a=1}^{\lfloor KT/2\rfloor}\binom{Kp}{a}a^{2da}p^{-2a}
 &\le \sum_{a=1}^{\lfloor KT/2\rfloor}\left(\frac{Ka^{2d}}{p}\right)^a\\
 &\le \sum_{a\ge1}\left(\frac{K^{2d+1}}{\sqrt p}\right)^a,
\end{aligned}
\]
where $a\le KT$ and $T^{2d}\le\sqrt p$.
Since $d$ is fixed, $K^{2d+1}=O_d((\log p)^{2d+1})=o(\sqrt p)$.
Thus the geometric series has  sum $o(1)$.
\end{proof}

\section{Distinguishing by error location}\label{sec:test}

We now give a test for any matrix $A$ whose rows
are indexed by $\F_p^d$ and whose columns have
affine flats as their supports.
The flats may have different dimensions, and
the nonzero coefficients are arbitrary.
The test does not require expansion.

\begin{lemma}[Recognition criterion]\label{lem:recognition}
Let $C,L,W\subseteq\F_p^m$ be linear codes with
$L\ne\{\mathbf 0\}$ and $C\star L\subseteq W$.
Accept $\mathbf y$ if some nonzero
$\boldsymbol\ell\in L$ satisfies
$\mathbf y\star\boldsymbol\ell\in W$.
The test accepts every $\mathbf c+\mathbf e$
with $\mathbf c\in C$ and $\wt(\mathbf e)<\dim L$,
and
\[
 \Pr_{\mathbf U\sim\Unif(\F_p^m)}
 [\text{the test accepts }\mathbf U]
 \le p^{\dim L+\dim W-\dmin(L)}.
\]
Given bases of $L$ and $W$, the test runs in
deterministic polynomial time.
\end{lemma}

\begin{proof}
\emph{Noisy words.}
For $\mathbf y=\mathbf c+\mathbf e$, we seek
a nonzero $\boldsymbol\ell\in L$ that vanishes
at every error position.
Write $\boldsymbol\ell$ in a basis of $L$.
Each condition $\ell_i=0$ for $i\in\supp(\mathbf e)$
gives one homogeneous linear equation in the
$\dim L$ coefficients.
Since $\wt(\mathbf e)<\dim L$, the system has
a nonzero solution.
The resulting $\boldsymbol\ell$ satisfies
$\boldsymbol\ell\star\mathbf e=\mathbf 0$, so
\[
 \mathbf y\star\boldsymbol\ell
 =\mathbf c\star\boldsymbol\ell
  +\mathbf e\star\boldsymbol\ell
 =\mathbf c\star\boldsymbol\ell
 \in C\star L\subseteq W.
\]
The error positions enter only in the existence
argument.
The algorithm checks membership in $W$ without
knowing them.

\emph{Uniform words.}
Fix a nonzero $\boldsymbol\ell\in L$ and
$\mathbf w\in W$.
The equality $\mathbf U\star\boldsymbol\ell=\mathbf w$
forces $U_i=w_i/\ell_i$ for every
$i\in\supp(\boldsymbol\ell)$.
This fixes at least $\dmin(L)$ independent
uniform coordinates, so the probability is at most
$p^{-\dmin(L)}$.
A union bound over at most $p^{\dim L+\dim W}$
pairs gives the claim.

\emph{Efficiency.}
Let the columns of $G\in\F_p^{m\times\dim L}$
and $V\in\F_p^{m\times\dim W}$ form bases of
$L$ and $W$, respectively.
Writing $\boldsymbol\ell=G\mathbf x$ and
$\mathbf w=V\mathbf h$, where
$\mathbf x\in\F_p^{\dim L}$ and
$\mathbf h\in\F_p^{\dim W}$, we have
\[
 \mathbf y\star\boldsymbol\ell=\mathbf w
 \quad\Longleftrightarrow\quad
 \diag(\mathbf y)G\mathbf x=V\mathbf h.
\]
Since $G$ has independent columns,
$\boldsymbol\ell\ne\mathbf 0$ exactly when
$\mathbf x\ne\mathbf 0$.
Gaussian elimination computes a basis of the
solution space in $(\mathbf x,\mathbf h)$.
A solution with $\mathbf x\ne\mathbf 0$ exists
exactly when some basis vector has a nonzero
$\mathbf x$ component.
\end{proof}

\paragraph{Restricting the locator to a flat.}
For a $b$-flat $F=\mathbf z_0+W$, choose a basis
$\mathbf v_1,\ldots,\mathbf v_b$ of $W$.
The affine bijection
\[
 \phi_F:\F_p^b\longrightarrow F,\qquad
 \phi_F(\mathbf t)
 =\mathbf z_0+\sum_{i=1}^b t_i\mathbf v_i
\]
gives local coordinates $t_F=\phi_F^{-1}$.
For $P\in\Poly_d(R)$, its restriction to $F$
in these coordinates is given by
\[
 (P\circ\phi_F)(t_1,\ldots,t_b)
 =P\left(\mathbf z_0+\sum_{i=1}^b t_i\mathbf v_i\right).
\]
Equivalently, we substitute
\(
 z_j=(\mathbf z_0)_j+\sum_{i=1}^b t_i(\mathbf v_i)_j
 \text{ for all }j\in[d]
\)
into $P(z_1,\ldots,z_d)$.
Since each substitution is affine linear,
the resulting polynomial has total degree at most $R$.
Hence $P\circ\phi_F\in\Poly_b(R)$.

\paragraph{Applying the criterion.}
For each column $j\in[n]$, let $F_j$ denote its support
and $b_j=\dim F_j$.
Write $t_j=\phi_{F_j}^{-1}:F_j\to\F_p^{b_j}$ for
the map that assigns to each point $\mathbf z\in F_j$
its local coordinates on $F_j$.
In particular,
\[
 (P\circ\phi_{F_j})(t_j(\mathbf z))=P(\mathbf z)
 \qquad\text{for every }\mathbf z\in F_j.
\]

\begin{proposition}[Weighted restriction bound]
\label{prop:weighted}
For $0\le R<p$, let
\[
 D_R=\binom{R+d}{d},\qquad
 B_R=\sum_{j=1}^n\binom{R+b_j}{b_j}.
\]
For every weighting $A$, the distinguisher $D$
in~\eqref{eq:test} accepts every
$A\mathbf s+\mathbf e$ with $\wt(\mathbf e)<D_R$,
and
\begin{equation}\label{eq:bound}
 \Pr_{\mathbf U}[D(A,\mathbf U)=1]
 \le p^{D_R+B_R-(1-R/p)m}.
\end{equation}
\end{proposition}

\begin{proof}
Recall that the Reed--Muller code $L_R$ consists
of the evaluation vectors
\(
 L_R=\left\{
 (P(\mathbf z))_{\mathbf z\in\F_p^d}
 :P\in\Poly_d(R)
 \right\}.
\)
Let $W_{A,R}$ be the space of vectors
$\mathbf w\in\F_p^m$ of the form
\[
 w_{\mathbf z}
 =\sum_{j:\mathbf z\in F_j}
 A_{\mathbf z,j}H_j(t_j(\mathbf z)),
 \qquad H_j\in\Poly_{b_j}(R).
\]
Since the $H_j$ have $B_R$ coefficients in total,
we have $\dim W_{A,R}\le B_R$.
For any $\mathbf s\in\F_p^n$ and $P\in\Poly_d(R)$,
setting $H_j=s_j(P\circ\phi_{F_j})$ gives
\[
 w_{\mathbf z}
 =\sum_{j:\mathbf z\in F_j}
 A_{\mathbf z,j}s_jP(\mathbf z)
 =(A\mathbf s)_{\mathbf z}P(\mathbf z).
\]
Hence $\im(A)\star L_R\subseteq W_{A,R}$.

Applying \thmref{Lemma}{lem:recognition} with
$C=\operatorname{im}(A)$, $L=L_R$, and $W=W_{A,R}$,
together with the bounds
\[
 \dim L_R=D_R,\qquad
 \dim W_{A,R}\le B_R,\qquad
 \dmin(L_R)\ge(1-R/p)m,
\]
gives both claims. 

Finally, the local coordinates on each $F_j$
can be computed from $A$ by choosing
$\mathbf z_0\in F_j$ and extracting a basis
from the differences $\mathbf z-\mathbf z_0$
for $\mathbf z\in F_j$.
\end{proof}

\section{Refuting the noisy \texorpdfstring{$k$}{k}-LIN conjecture: decision version}
\label{sec:mixed}

We now combine the expanding support construction
of Section~\ref{sec:expand} with the distinguishing
test of Section~\ref{sec:test}.
In fact, our distinguisher $D$ is rather simple:
\textbf{
Given $(A,\mathbf y)$, the distinguisher checks whether
there exists a nonzero $P\in L_R$ such that
\(
 P\star\mathbf y\in\operatorname{im}(A)\star L_R.
\)
}
We first obtain a counterexample to the decision
conjecture, and then modify the construction to
achieve a near-linear number of equations.

\subsection{A first counterexample}\label{sec:first}

Fix $\eps>0$ and choose an integer $d\ge5$ such that
\(
 \frac{3}{d-3}<\eps.
\)
For each sufficiently large prime $p$, fix a support
satisfying \thmref{Lemma}{lem:expansion}.
Recall that
\[
 m=p^d,\qquad n=Kp^3,\qquad
 K=\lceil\log p\rceil,\qquad h=d-3.
\]
All $n$ columns are supported on $h$-flats.

Set $\eta=(\log n)^{-1-\eps}$.
By \thmref{Proposition}{prop:weighted}, it suffices
to choose a degree $R<p$ such that
\begin{equation}\label{eq:criterion}
 D_R>2\eta m,
 \qquad
 D_R+B_R+\frac Rp m\le\frac m2.
\end{equation}
The first inequality ensures that a nonzero locator
exists whenever the number of errors is at most
$2\eta m$.
The second ensures that a uniform input is accepted
with negligible probability.

We would like to choose $R$ large enough to accommodate
the errors, while keeping $B_R$ a small fraction of $m$.
Since all $n=Kp^3$ columns are supported on $h$-flats,
we have
\[
 D_R=\binom{R+d}{d},
 \qquad
 B_R=Kp^3\binom{R+h}{h}.
\]
In particular, $B_R/m=\Theta_d(K(R/p)^h)$ for large $R$.
This suggests choosing $R=\Theta_d(p/K^{1/h})$.
Specifically, set
\[
 R=\left\lfloor\frac{p}{4K^{1/h}}\right\rfloor.
\]
Using $m=p^d$ and $h=d-3$, we obtain
\begin{align*}
 \frac{D_R}{m}
 &=\frac{1+o(1)}{d!}\left(\frac Rp\right)^d
 =\Theta_d\left(K^{-1-3/(d-3)}\right),\\
 \frac{B_R}{m}
 &=\frac{1+o(1)}{h!}K\left(\frac Rp\right)^h
 =\frac{1}{4^h h!}+o(1).
\end{align*}
Since $K=\Theta_d(\log n)$ and $3/(d-3)<\eps$,
we have $\eta m=o(D_R)$.
Together with $D_R=o(m)$, $R=o(p)$ and $h\ge2$,
this verifies both inequalities in~\eqref{eq:criterion}
for sufficiently large $p$.

We can now apply \thmref{Proposition}{prop:weighted}.
For every weighting $A$, the second inequality
in~\eqref{eq:criterion} gives
\[
 \Pr_{\mathbf U}[D(A,\mathbf U)=1]
 \le p^{-m/2}.
\]
On the other hand, the first inequality guarantees
that the test accepts every $A\mathbf s+\mathbf e$
with $\wt(\mathbf e)\le2\eta m$.
Since $\wt(\mathbf e)$ is binomial with mean $\eta m$,
a Chernoff bound gives
\[
 \Pr_{\mathbf s,\mathbf e}
 [D(A,A\mathbf s+\mathbf e)=1]
 \ge 1-\exp(-\eta m/3).
\]
Both error probabilities are negligible in $n$.

Moreover, the test runs in deterministic polynomial
time.
The linear system~\eqref{eq:test} has $m=p^d$
equations in $D_R+B_R=O(m)$ unknowns, so Gaussian
elimination takes $O(m^3)$ field operations.
Since $d$ is fixed, $m=n^{O_d(1)}$ and
$\log p=O(\log n)$, the running time is polynomial
in $n$.


\subsection{A near-linear number of equations}
\label{sec:lines}

The preceding construction already refutes the
decision conjecture, but it uses
$m=(n/K)^{d/3}$ equations.
While increasing $d$ allows us to tolerate noise
rates closer to $1/\log n$, it also increases
the exponent of $n$.
We now show how to achieve $m=O(n^{1+\delta})$
for any fixed $\delta>0$ while retaining the
same noise tolerance.

The idea is to keep the row set fixed and add
variables without substantially increasing the
size of the linear system used by the distinguisher.
To this end, we add columns supported on affine lines.
Each such column introduces a new variable,
but its corresponding local polynomial is univariate
and hence requires only $R+1$ coefficients
in~\eqref{eq:test}.
Since $R=o(p)$, we can add $\Theta_d(p^{d-1})$
columns at a total cost of $o(m)$ additional unknowns.

For each $j\in[d]$, append a layer consisting
of all lines parallel to the $j$th coordinate axis.
Each line is determined by fixing the remaining
$d-1$ coordinates, so each layer contributes
$p^{d-1}$ columns.
Writing $n$ for the total number of columns,
the enlarged support has parameters
\begin{equation}\label{eq:parameters}
 m=p^d,\qquad n=Kp^3+dp^{d-1},\qquad k=K+d.
\end{equation}

A single coordinate layer already suffices to
achieve $n=\Theta_d(p^{d-1})$.
Using all $d$ directions also gives an expansion
guarantee for sets of arbitrary size, yielding
the non-compression property discussed in the
introduction.

\begin{lemma}[Global expansion]\label{lem:global}
For every choice of the random layers,
the enlarged support satisfies
\begin{equation}\label{eq:global}
 |\Gamma_I(S)|\ge d|S|^{1-1/d}
 \qquad\text{for every }S\subseteq\F_p^d.
\end{equation}
\end{lemma}

\begin{proof}
For each $j\in[d]$, two points lie on the same
line parallel to the $j$th coordinate axis
if and only if they have the same projection
under $\pi_j$.
Thus exactly $|\pi_j(S)|$ columns in the $j$th
coordinate layer meet $S$.
By the arithmetic--geometric mean inequality
and~\eqref{eq:LW},
\[
 |\Gamma_I(S)|
 \ge\sum_{j=1}^d|\pi_j(S)|
 \ge d\left(\prod_{j=1}^d|\pi_j(S)|\right)^{1/d}
 \ge d|S|^{1-1/d}.
 \qedhere
\]
\end{proof}

We are now ready to prove \thmref{Theorem}{thm:main}.
It remains to verify that adding the coordinate
layers achieves the desired number of variables
while preserving both small-set expansion and the
distinguishing guarantees.

\begin{proof}[Proof of \thmref{Theorem}{thm:main}]
Fix $\eps,\delta>0$ and choose an integer $d\ge5$
such that
\[
 \frac{3}{d-3}<\eps,
 \qquad
 \frac{1}{d-1}\le\delta.
\]
For each sufficiently large prime $p$, take a support
satisfying \thmref{Lemma}{lem:expansion} and append
the $d$ coordinate layers described above.

We first verify the parameters of the enlarged support.
Applying \thmref{Lemma}{lem:global} to the entire
row set gives $n\ge dm^{1-1/d}$, hence
\[
 m\le(n/d)^{1+1/(d-1)}\le n^{1+\delta}.
\]
Moreover, by~\eqref{eq:parameters},
$n=\Theta_d(p^{d-1})$.
Therefore $n<m$, $p=n^{\Omega(1)}$, and
$k=\Theta_d(\log n)$.

The enlarged support also retains the small-set
expansion of the original construction, since adding
columns preserves all existing neighbors.
Set $a=1/(4d^2)$.
Since $n<m=p^d$, we have
$n^a\le p^{1/(4d)}$.
Thus, by \thmref{Lemma}{lem:expansion},
every $S$ with $|S|\le n^a$ satisfies
\[
 |\Gamma_I(S)|
 \ge(K-d+1)|S|
 =\left(1-\frac{2d-1}{k}\right)k|S|
 =\bigl(1-O_d(1/\log n)\bigr)k|S|.
\]
If we additionally require $1-1/d\ge\beta$,
then \thmref{Lemma}{lem:global} also gives the
non-compression property
$|\Gamma_I(S)|\ge |S|^\beta$ for every $S$.

It remains to show that the new columns do not
interfere with the distinguishing test.
Keep the degree $R$ from Section~\ref{sec:first}.
The additional columns leave $D_R$ unchanged.
Each additional column is supported on an affine
line, so its corresponding local polynomial $H_j$
is univariate of degree at most $R$ and contributes
$R+1$ coefficients to $B_R$.
Therefore, $B_R$ increases by at most
\[
 dp^{d-1}(R+1)
 =dm\frac{R+1}{p}
 =o(m).
\]
Since $K=\Theta_d(\log n)$ still holds for the
enlarged support, we retain $\eta m=o(D_R)$ and
$B_R/m\le1/32+o(1)$.
Hence both inequalities in~\eqref{eq:criterion}
remain valid.

Consequently, the enlarged support retains the
distinguishing guarantees established in
Section~\ref{sec:first}.
For every weighting $A$, we have
\[
 \Pr[D(A,\mathbf y)=1]
 \ge1-\exp(-\eta m/3),
 \qquad
 \Pr[D(A,\mathbf U)=1]\le p^{-m/2}.
\]
Both error probabilities are negligible in $n$.
The linear system still has $m$ equations and
$D_R+B_R=O(m)$ unknowns, so the test runs in
deterministic polynomial time.

Together with the parameter and expansion bounds
above, these guarantees establish all the claims
of the theorem.
Letting $p$ range over sufficiently large primes
gives infinitely many distinct values of $n$.
\end{proof}

\section{Refuting the noisy \texorpdfstring{$k$}{k}-LIN conjecture:
search version}
\label{sec:search}

We now show that the same linear system can be used
to recover the secret when the weights are random.
We use the support constructed in Section~\ref{sec:lines}
and retain the degree $R$ from Section~\ref{sec:first}.
Recall that
\[
 R=n^{\Omega(1)},\qquad R=o(p),\qquad
 \eta m=o(D_R),\qquad B_R/m\le1/16.
\]
All local coordinates are chosen independently of
the weights.

We need an error-density bound that holds simultaneously
for all unions of column supports.
Let $E\subseteq[m]$ be the set of potential error
positions, with each row included independently
with probability $\eta$.
For $J\subseteq[n]$, write
$U_J=\bigcup_{j\in J}F_j$.
Since each column meets at least $p$ rows and each
row meets $k$ columns, $|U_J|\ge p|J|/k$.
With probability $1-\negl(n)$ over $E$,
\begin{equation}\label{eq:search-density}
 |E\cap U_J|\le2\eta|U_J|
 \qquad\text{for every }J\subseteq[n].
\end{equation}
Indeed, a Chernoff bound and a union bound give
failure probability at most
\[
 \sum_{r=1}^n\binom nr
 \exp(-\eta pr/(3k))=\negl(n),
\]
since $\eta p/k=n^{\Omega(1)}$.

Fix any $E$ satisfying~\eqref{eq:search-density}.
Recall that $b_j=\dim F_j$ and
$t_j:F_j\to\F_p^{b_j}$ gives the local coordinates
on $F_j$.
The following lemma will ensure that every solution
of the linearized system is consistent with the
true secret.

\begin{lemma}[Injectivity on uncorrupted rows]
\label{lem:search-injective}
With probability $1-\negl(n)$ over $A$, the only tuple
$(G_1,\ldots,G_n)$ with $G_j\in\Poly_{b_j}(R)$ satisfying
\begin{equation}\label{eq:search-clean}
 \sum_{j:\mathbf z\in F_j}
 A_{\mathbf z,j}G_j(t_j(\mathbf z))=0
 \qquad(\mathbf z\notin E)
\end{equation}
is the zero tuple.
\end{lemma}

\begin{proof}
Fix a nonzero tuple $(G_1,\ldots,G_n)$ and let
$J=\{j:G_j\ne0\}$.
Write
\[
 q_j=\binom{R+b_j}{b_j},
 \qquad q=\sum_{j\in J}q_j.
\]
For fixed $J$, there are at most $p^q$ such tuples.

Let
\[
 T=\bigcup_{j\in J}
 \{\mathbf z\in F_j\setminus E:
   G_j(t_j(\mathbf z))\ne0\}.
\]
Each row in $T$ gives a nontrivial linear equation
in the random weights.
Conditioning on all but one weight with a nonzero
coefficient, the equation holds with probability
at most $1/(p-1)$.
By independence across rows, the probability
that~\eqref{eq:search-clean} holds is at most
$(p-1)^{-|T|}$.

To bound $|T|$ despite overlaps among the supports,
we use a weighted counting argument.
For each $j\in J$, the Schwartz--Zippel lemma
and~\eqref{eq:search-density} give
\[
 |F_j\cap T|
 \ge(1-R/p-2\eta)|F_j|
 \ge |F_j|/2.
\]
Distribute $q_j$ units of weight uniformly over
each $F_j$, for all $j\in[n]$.
Since each point belongs to exactly one flat
per layer, its total weight is
\begin{equation}\label{eq:search-load}
 \sum_{j:\mathbf z\in F_j}\frac{q_j}{|F_j|}
 =K\frac{\binom{R+h}{h}}{p^h}
   +d\frac{R+1}{p}
 =\frac{B_R}{m}\le\frac1{16}.
\end{equation}
Counting the weight received by $T$ gives
\[
 \frac q2
 \le\sum_{j\in J}\frac{q_j}{|F_j|}|F_j\cap T|
 \le\sum_{\mathbf z\in T}
       \sum_{j:\mathbf z\in F_j}\frac{q_j}{|F_j|}
 \le\frac{|T|}{16}.
\]
Hence $|T|\ge8q$.

For fixed $J$, a union bound over all candidate
tuples gives failure probability at most
\[
 p^q(p-1)^{-8q}\le p^{-3q}.
\]
Since $b_j\ge1$, we have $q_j\ge R+1$ and hence
$q\ge(R+1)|J|$.
A union bound over all nonempty $J$ gives
\[
 \sum_{r=1}^n\binom nr p^{-3(R+1)r}
 \le\sum_{r=1}^n
       \left(np^{-3(R+1)}\right)^r
 =\negl(n),
\]
since $R=n^{\Omega(1)}$.
\end{proof}

To guarantee progress after some variables have
been recovered, we also need a lower bound on the
number of independent polynomial evaluations on
the remaining rows.

\begin{lemma}[Rank under restriction]
\label{lem:search-rank}
For every $S\subseteq\F_p^d$, the evaluation map
\[
 \mathrm{ev}_S:\Poly_d(R)\to\F_p^S,
 \qquad
 P\mapsto(P(\mathbf z))_{\mathbf z\in S}
\]
has rank at least $D_R|S|/m$.
\end{lemma}

\begin{proof}
Since $\dim L_R=D_R$, there exists a set
$X\subseteq\F_p^d$ of $D_R$ points whose evaluations
are linearly independent.
For any $\mathbf a\in\F_p^d$, the map
$P\mapsto P(\cdot+\mathbf a)$ is an invertible
linear map on $\Poly_d(R)$.
Thus the evaluations on $X+\mathbf a$ remain
linearly independent.

For a uniformly random $\mathbf a\in\F_p^d$,
\[
 \mathbb E_{\mathbf a}|(X+\mathbf a)\cap S|
 =\sum_{\mathbf x\in X}
   \Pr_{\mathbf a}[\mathbf x+\mathbf a\in S]
 =\frac{D_R|S|}{m}.
\]
Hence some translate of $X$ meets $S$ in at least
$D_R|S|/m$ points whose evaluations are linearly
independent.
\end{proof}

We now combine the two lemmas to prove that
every recovered coordinate is correct and that
each round reduces the remaining row set by at
least half.

\begin{proof}[Proof of \thmref{Theorem}{thm:search}]
Assume~\eqref{eq:search-density} and the conclusion
of \thmref{Lemma}{lem:search-injective}.
Since $A$ and $E$ are sampled independently,
these events hold jointly with probability
$1-\negl(n)$.

\paragraph{Algorithm.}
Let $J$ index the unrecovered coordinates and
$U_J=\bigcup_{j\in J}F_j$ the rows involving them.
Initialize $J=[n]$ and $\mathbf y'=\mathbf y$.
Repeat the following steps until $J$ is empty.

\begin{enumerate}
 \item Compute a basis of the solution space of
 \begin{equation}\label{eq:search-residual}
  y'_{\mathbf z}P(\mathbf z)
  =\sum_{j\in J:\mathbf z\in F_j}
   A_{\mathbf z,j}H_j(t_j(\mathbf z))
  \qquad(\mathbf z\in U_J),
 \end{equation}
 where the unknowns are the coefficients of
 $P\in\Poly_d(R)$ and $H_j\in\Poly_{b_j}(R)$
 for $j\in J$.

 \item For each $j\in J$, if some basis solution
 satisfies $P(\mathbf z)\ne0$ at some
 $\mathbf z\in F_j$, recover
 \[
  \hat s_j=\frac{H_j(t_j(\mathbf z))}{P(\mathbf z)}
 \]
 using that solution.

 \item Let $J'$ index the remaining coordinates.
 Abort if $|U_{J'}|>|U_J|/2$.
 Otherwise, update
 \[
  \mathbf y'\leftarrow\mathbf y'
  -\sum_{j\in J\setminus J'}\hat s_j A_{\cdot,j},
  \qquad J\leftarrow J'.
 \]
\end{enumerate}

\paragraph{Correctness.}
Assuming inductively that all previous recoveries
are correct, we have
\[
 y'_{\mathbf z}
 =\sum_{j\in J}A_{\mathbf z,j}s_j+e_{\mathbf z}.
\]
For any solution of~\eqref{eq:search-residual}, define
\[
 G_j=
 \begin{cases}
  H_j-s_j(P\circ\phi_{F_j}) & j\in J,\\
  0 & j\notin J.
 \end{cases}
\]
Substituting the expression for $y'_{\mathbf z}$
into~\eqref{eq:search-residual} gives
\[
 \sum_{j:\mathbf z\in F_j}
 A_{\mathbf z,j}G_j(t_j(\mathbf z))
 =e_{\mathbf z}P(\mathbf z)=0
 \qquad(\mathbf z\in U_J\setminus E).
\]
The sum also vanishes outside $U_J$, since all
$G_j$ with $j\notin J$ are zero.
Thus the tuple satisfies~\eqref{eq:search-clean}
on every uncorrupted row.

By \thmref{Lemma}{lem:search-injective}, all $G_j$
are zero, so
\[
 H_j=s_j(P\circ\phi_{F_j})
 \qquad\text{for every }j\in J.
\]
Hence every coordinate recovered in Step~2 is correct,
completing the induction.

\paragraph{Progress.}
Every polynomial $P\in\Poly_d(R)$ vanishing on
$E\cap U_J$ extends to a solution
of~\eqref{eq:search-residual} by taking
$H_j=s_j(P\circ\phi_{F_j})$.
Such a polynomial must also vanish on $U_{J'}$.
Otherwise, some basis solution would have a locator
nonzero at a point of $U_{J'}$, and Step~2 would
have recovered an additional coordinate in $J'$,
a contradiction.

Thus vanishing on $E\cap U_J$ implies vanishing
on $U_{J'}$.
The former imposes at most $|E\cap U_J|$ independent
linear constraints on $P$, while the latter imposes
at least $D_R|U_{J'}|/m$ by
\thmref{Lemma}{lem:search-rank}.
Together with~\eqref{eq:search-density}, this gives
\[
 \frac{D_R}{m}|U_{J'}|
 \le |E\cap U_J|
 \le2\eta|U_J|.
\]
Since $\eta m=o(D_R)$, for sufficiently large $n$,
\[
 |U_{J'}|
 \le\frac{2\eta m}{D_R}|U_J|
 \le\frac12|U_J|.
\]

Therefore the algorithm never aborts under the
assumed events and the remaining row set becomes
empty after $O(\log m)$ rounds.
Since every column has nonempty support, all secret
coordinates have then been recovered correctly.

The abort condition ensures that the algorithm
runs for at most $O(\log m)$ rounds on every input.
Each round solves a linear system with at most
$m$ equations and $D_R+B_R=O(m)$ unknowns.
Since $m$ and $p$ are polynomial in $n$, the algorithm
runs in deterministic polynomial time.

Finally, the two assumed events hold simultaneously
for all residual systems, and the recovery guarantee
applies to every secret and every error vector
supported on $E$.
Since these events hold with probability
$1-\negl(n)$, we conclude that
\[
 \Pr_{A,\mathbf s,\mathbf e}
 [\mathcal A(A,A\mathbf s+\mathbf e)=\mathbf s]
 \ge1-\negl(n).\qedhere
\] 
\end{proof}
\section*{AI Disclosure}

We used ChatGPT 6.2 Sol and 6.3 Astra extensively in the
development of this work. Motivated by the recent
counterexamples to noisy $k$-XOR~\cite{BLRS26,HS26},
we proposed investigating whether similar techniques
could refute other cryptographic hardness conjectures.
Through discussions with the models, we identified
the noisy $k$-LIN conjectures of~\cite{GHJS25}
over large prime fields as a target.

Following the decisional result, we proposed exploiting
random weights to enforce consistency in the linear
relaxation and thereby enable secret recovery.
The models contributed the weighted double-counting
and translation arguments underlying the recovery algorithm.
We carefully examined the proofs, probability bounds,
and parameter choices, with particular attention to
the correctness of the recovery algorithm.

The models also assisted with literature review and
exposition. We take full responsibility for the
correctness and content of this paper.
 
\end{document}